\documentclass[prc,twocolumn,superscriptaddress,amsmath,amssymb,floatfix]{revtex4-2}
\usepackage[T1]{fontenc}
\usepackage{lmodern}
\usepackage{graphicx}
\usepackage{bm}
\usepackage[colorlinks=true,linkcolor=blue,citecolor=blue,urlcolor=blue]{hyperref}
\newcommand{\Kb}{\bar K}
\newcommand{\dd}{\mathrm{d}}
\newcommand{\ii}{\mathrm{i}}
\newcommand{\ee}{\mathrm{e}}

\begin{document}

\title{$K^-d$ femtoscopy and kaonic deuterium from coupled-channel Faddeev equations:\\
comparison with ALICE and SIDDHARTA-2}

\author{Sajjad Marri}
\affiliation{Department of Physics, Isfahan University of Technology, Isfahan 84156-83111, Iran}
\author{Zahra Rezaei}
\affiliation{Department of Physics, Isfahan University of Technology, Isfahan 84156-83111, Iran}

\date{\today}

\begin{abstract}
We compute the $K^-d$ femtoscopic correlation function using the half-off-shell $K^-d$ 
amplitude obtained from the coupled-channel Alt--Grassberger--Sandhas (AGS) equations 
for the $\Kb NN$--$\pi\Sigma N$--$\pi\Lambda N$ system. From the same strong amplitude 
we also obtain the 1s level of kaonic deuterium. Both observables are compared with 
recent ALICE Pb--Pb data and with the first SIDDHARTA-2 kaonic-deuterium measurement. 
The strong-interaction problem is solved numerically exactly within a restricted model 
space: $s$-wave separable two-body interactions, isospin-averaged masses, an $s$-wave 
deuteron, no non-mesonic absorption, and no Coulomb force in the three-body equations. 
The solution uses contour rotation, which we show remains valid for real on-shell momenta 
well above the deuteron breakup threshold. The deuteron-projected $K^-d$ wave function 
is constructed from the half-off-shell amplitude without further approximation. Two 
further steps are approximate. The Coulomb interaction is added at the $K^-d$ two-body 
level, under the assumption that the Coulomb correction does not depend on the three-body 
structure, and the atomic level is obtained from a phase-equivalent $K^-d$ potential. We 
test both steps with twelve phase-equivalent potentials of different off-shell form, local 
and nonlocal. With the Gaussian source radii obtained by ALICE from the same data and no 
further parameter, the calculation is consistent with the measured correlation functions 
in all three centrality classes ($\chi^2=62$ for 72 points with uncorrelated systematic 
errors, 88 if they are fully correlated within each class). The Coulomb correction changes 
by at most 4\% between the twelve potentials. For the smallest ALICE source the strong-
interaction part of the correlation function differs between the twelve phase-equivalent 
potentials by up to 0.03, so the on-shell amplitude alone does not fix it at this level. 
The exact AGS result lies inside the band of the twelve forms; a separable potential of 
range $\approx1$~fm reproduces it to $2\times10^{-3}$, while local potentials deviate by 
up to 0.02. The shape of the source is a larger effect: non-Gaussian sources with the same 
mean-square radius change $C(k)$ by up to 0.07, more than the differences between the 
$\Kb N$ models. For kaonic deuterium, without three-body Coulomb, we estimate the error 
of the two-body reduction by applying it to seven cases for which exact three-body 
calculations with Coulomb are published. Within the quoted uncertainty budget, which does 
not include the deuteron $D$ state, non-mesonic absorption or a particle-basis treatment, 
the calculated shift for the four $\Kb N$ potentials is $0.8$--$1.2\sigma$ from the 
SIDDHARTA-2 value and the width $0.9$--$1.6\sigma$ above it; with the calibration the 
deviations are $0.7$--$1.0\sigma$ and $0.6$--$1.2\sigma$. The largest theoretical 
uncertainties come from the $NN$, $\Sigma N$--$\Lambda N$ and $\pi N$ inputs. The relative 
sign of the $\Sigma N$--$\Lambda N$ transition strength, which two-body data do not fix, 
moves the shift by about 70~eV.
\end{abstract}

\maketitle

\section{Introduction}

The antikaon--nucleon interaction near threshold is dominated by the $\Lambda(1405)$
resonance and plays a central role in low-energy strangeness physics~\cite{Hyodo2012}.
Kaonic hydrogen~\cite{SIDDHARTA2011,SIDDHARTA2_KH}, together with $K^-p$ scattering and the
threshold branching ratios, constrains mainly the $K^-p$ combination of the isospin $I=0$ and $I=1$
amplitudes. The $I=1$ part on its own, or equivalently the $K^-n$ interaction, is much less
constrained. Light antikaon--nuclear systems such as $K^-d$ give access to this part and, through
the strongly attractive $I=0$ channel, to possible $\Kb NN$ quasi-bound states~\cite{E15_2019}.

Two new types of data have become available. ALICE has measured femtoscopic $K^-d$ correlation
functions in Pb--Pb collisions at $\sqrt{s_{NN}}=5.02$~TeV and extracted a $K^-d$ scattering length
within the Lednick\'y--Lyuboshitz (L-L) model~\cite{ALICE_Kd,LL1982}, following earlier $K^+d$ and
$pd$ studies in pp collisions~\cite{ALICE_pd}. SIDDHARTA-2 has reported the first observation of
kaonic-deuterium X-rays, with
$\varepsilon_{1s}=-810.9\pm24.5\,\text{(stat)}\pm2.1\,\text{(syst)}$~eV and
$\Gamma_{1s}=812\pm97\,\text{(stat)}\pm33\,\text{(syst)}$~eV~\cite{SIDDHARTA2_KD}. Both are
three-body observables that depend on the internal structure of the deuteron and on multiple
scattering of the antikaon on the two nucleons.

Existing calculations of the $K^-d$ correlation function use the impulse approximation or the
fixed-center approximation (FCA) to the Faddeev equations~\cite{Ramos2025,TorresRincon2026,BCN2026}.
Compared with exact solutions, the FCA can deviate by 10--25\% in the $K^-d$ scattering length, and
in particular in its real part~\cite{Shevchenko2011,BCN2026}. Exact Faddeev (AGS) calculations of
the $\Kb NN$ system exist for the $K^-d$ scattering length and kaonic
deuterium~\cite{Shevchenko2011,Shevchenko2012,RevaiShevchenko2014,Bahaoui2003,Mizutani2013} and for the $K^-pp$ and $K^-d$
quasi-bound states~\cite{Shevchenko2007,Shevchenko2020,Shevchenko2025}. Kaonic deuterium has also been
computed directly as a three-body atom with Coulomb, in Faddeev form~\cite{Doleschall2015,Revai2016}
and with correlated Gaussians~\cite{Hoshino2017}. To our knowledge exact three-body amplitudes have
not been used for femtoscopy.

This work makes three contributions. The first is methodological: we show that contour rotation
gives the AGS solution for real on-shell momenta above the breakup threshold, and that the
deuteron-projected $K^-d$ wave function follows from the half-off-shell amplitude. The second is
the computation of the $K^-d$ correlation function from this wave function and its comparison with
the ALICE data. The third is a consistent analysis of kaonic deuterium together with the new
SIDDHARTA-2 kaonic-hydrogen result~\cite{SIDDHARTA2_KH}, with a theoretical uncertainty budget.
A physical result of the femtoscopic part is that, for the smallest ALICE source, phase-equivalent
two-body $K^-d$ potentials of different off-shell form give correlation functions that differ by
up to 0.03, so that the on-shell amplitude does not determine $C(k)$ at this level. We also show
that, with present data, the assumed source shape matters more than this effect.

The levels of approximation involved are stated explicitly in Sec.~\ref{sec:levels}, and the
limitations are collected in Sec.~\ref{sec:limitations}.

\section{Formalism}\label{sec:formalism}

\begin{figure*}[t]
\includegraphics[width=\textwidth]{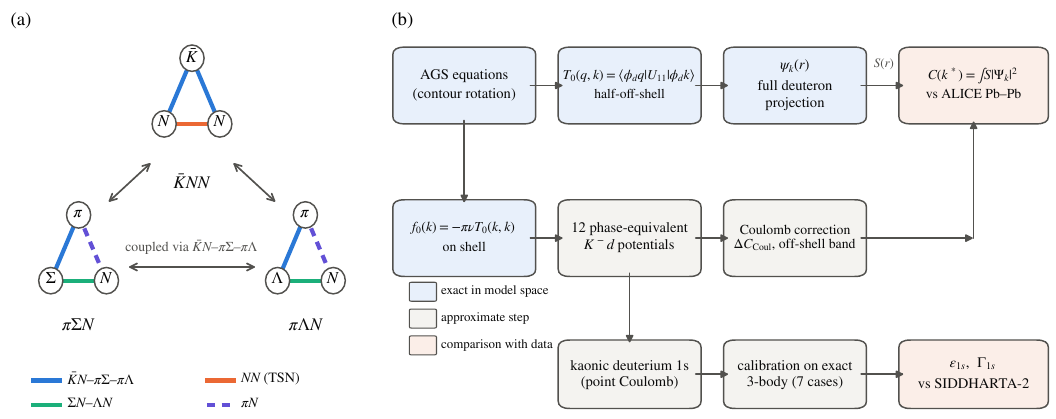}
\caption{(a) Particle channels of the three-body problem and the pair interactions included
($\pi N$ optional). The $\Kb NN$, $\pi\Sigma N$ and $\pi\Lambda N$ channels are coupled through the
$\Kb N$--$\pi\Sigma$--$\pi\Lambda$ interaction. (b) Calculation chain. Blue: exact within the model
space; gray: approximate steps, tested with twelve phase-equivalent potentials and, for the atom,
calibrated on exact three-body calculations; red: comparison with data.}
\label{fig:scheme}
\end{figure*}

Figure~\ref{fig:scheme} summarizes the calculation: the particle channels and pair interactions
of the three-body problem, and the steps that lead from the AGS amplitudes to the correlation
function and to the kaonic-deuterium level.

\subsection{Two-body input}\label{sec:twobody}
All interactions are $s$-wave and separable,
$V(\bm k,\bm k')=\sum_{mn}g_m(k)\lambda_{mn}g_n(k')$, with form factors that are sums of terms
$c/(k^2+\beta^2)^{n}$, $n=1,2$. We use $\hbar=c=1$, $\langle\bm k|\bm k'\rangle=\delta^3(\bm k-\bm k')$
and non-relativistic propagators. Then
\begin{equation}
\begin{split}
\tau(E)&=\bigl[1-\lambda\,\mathcal G(E)\bigr]^{-1}\lambda,\\
\mathcal G_{mn}(E)&=-2\mu\!\sum_{t,t'}c_tc'_{t'}\,K_{n_tn_{t'}}(\beta_t,\beta'_{t'},\kappa),\\
\kappa&=\sqrt{-2\mu E}.
\end{split}
\end{equation}
The loop integrals are evaluated in closed form. For example,
$K_{11}(a,b,c)=\int\dd^3k\,[(k^2+a^2)(k^2+b^2)(k^2+c^2)]^{-1}=2\pi^2/[(a+b)(b+c)(c+a)]$, and the
higher powers follow by differentiation with respect to $a^2$ and $b^2$. Hence $\tau$ is known
analytically on every Riemann sheet. Amplitudes are $f=-4\pi^2\mu T$, and the scattering length is
$a=f(0)$. In this convention a negative $\mathrm{Re}\,a$ is \emph{compatible with} a
near-threshold (quasi-)bound state, but it is not proof of one. Quasi-bound states are identified
in this work only through explicit pole searches (Sec.~\ref{sec:val}).

\subsubsection{$\Kb N$--$\pi\Sigma$--$\pi\Lambda$}
 We use the four phenomenological potentials of
Ref.~\cite{Shevchenko2025}: one-pole (1-pole A/B) and two-pole (2-pole A/B) versions of the
$\Lambda(1405)$. They couple the $\Kb N$ and $\pi\Sigma$ channels, plus $\pi\Lambda$ for $I=1$.
We checked the normalization convention by reproducing the published $\Lambda(1405)$ poles. For
2-pole A we obtain $1431.2-41.3\ii$ and $1354.5-93.0\ii$~MeV, against $1428.2-40.9\ii$ and
$1355.3-95.6\ii$~MeV in Ref.~\cite{Shevchenko2025}. The remaining 2--3~MeV difference comes from the
two-digit rounding of the published strengths. For benchmarking we also use the earlier one- and
two-pole potentials of Refs.~\cite{RevaiShevchenko2009,Shevchenko2011}. 

\subsubsection{$NN$}
 We use the two-term separable TSN potential, fitted to the Argonne V18
$^3S_1$ phase shifts~\cite{Shevchenko2020}. It gives $B_d=2.229$~MeV and $a_{np}=-5.396$~fm
(published values: $2.2246$~MeV and $-5.400$~fm). The potential acts only in the $s$ wave, so the
deuteron has no $D$-state component in this work. This limitation is discussed in
Sec.~\ref{sec:limitations}.

\subsubsection{$\Sigma N$--$\Lambda N$}
 We use the spin-dependent Yamaguchi model of
Ref.~\cite{Shevchenko2011} in the spin-triplet channel ($S=1$), which is the relevant one for
$K^-d$. It gives $a_{\Sigma N}^{I=1/2}=-3.17+1.30\ii$~fm. This interaction is only weakly
constrained by data, and its published strengths have one or two significant digits. To estimate
the uncertainty we also use the spin-independent version and omit the interaction altogether.

\subsubsection{$\pi N$}
 The baseline is a separable potential with the dipole form factor of
Ohnishi \emph{et al.}~\cite{Ohnishi2013}, $g(q)=[\Lambda^2/(\Lambda^2+q^2)]^2$ with
$\Lambda=400$~MeV (labelled OIKS below). Its strengths are fixed analytically to the scattering
lengths $a_{1/2}=0.257$~fm and $a_{3/2}=-0.112$~fm. As a variation we use the ranges of
Ref.~\cite{Shevchenko2025} together with the scattering lengths quoted there ($\pm0.34$~fm).
Varying $\Lambda$ between 300 and 600~MeV changes $\mathrm{Re}\,a_{K^-d}$ by $\pm0.02$~fm.

\subsection{AGS equations}\label{sec:ags}
The $K^-d$ system has $I=1/2$, $S=1$ and $L=0$. We label the particles as meson (1), baryon A (2)
and baryon B (3). The particle channels are $\alpha=\Kb NN$, $\pi\Sigma N$, $\pi N\Sigma$,
$\pi\Lambda N$ and $\pi N\Lambda$. The channels $\pi N\Sigma$ and $\pi N\Lambda$ are the mirror
images of $\pi\Sigma N$ and $\pi\Lambda N$ under A$\leftrightarrow$B; they are reached when the
antikaon converts on nucleon B instead of nucleon A. Every two-body $T$ matrix is assigned
symmetrically under this exchange.

Baryon--baryon pair states are always coupled in the order (hyperon, nucleon), and meson--baryon
pairs in the order (meson, baryon). With this choice the mirror operation maps each pair state onto
its partner with no extra phase. The Hamiltonian is then symmetric under A$\leftrightarrow$B, and
the initial $K^-d$ state ($NN$ in $I=0$, $S=1$) is antisymmetric. As a result, the solution of the
AGS equations for distinguishable labels~\cite{AGS} is automatically antisymmetric, and the
elastic amplitude between antisymmetric $K^-d$ states is the physical one.

Spin--isospin recoupling coefficients $R_{ij}^\alpha$ are computed numerically as overlaps of
three-particle states constructed from Clebsch--Gordan coefficients in the product basis. Explicit
values are given in Appendix~\ref{app:recoupling}. With $X_{ij}=\langle g_i|G_0U_{ij}G_0|g_j\rangle$
the AGS equations read
\begin{equation}
\begin{split}
X_{ij}^{\alpha\beta}(p,p';z)={}&\delta_{\alpha\beta}Z^\alpha_{ij}(p,p';z)\\
&+\sum_{k\ne i}\sum_{\gamma}\int_0^\infty\!\dd p''p''^2\,
Z^\alpha_{ik}(p,p'';z)\\
&\times\tau_k^{\alpha\gamma}\bigl(z-E_k(p'')\bigr)\,X_{kj}^{\gamma\beta}(p'',p';z),
\end{split}
\label{eq:AGS}
\end{equation}
with the $s$-wave exchange kernel
\begin{equation}
\begin{split}
Z_{ij}^{\alpha}(p,p';z)={}&R_{ij}^{\alpha}\,2\pi\!\int_{-1}^{1}\!\dd x\,
g_i\bigl(p'^2+a^2p^2+2a\,pp'x\bigr)\\
&\times g_j\bigl(p^2+b^2p'^2+2b\,pp'x\bigr)\\
&\times\bigl[z-\Delta_\alpha-p^2/2\mu_{il}-p'^2/2\mu_{jl}\\
&\qquad-pp'x/m_l\bigr]^{-1},
\end{split}
\end{equation}
where $i$ and $j$ label the spectators of the two pairs, with Jacobi momenta $p$ and $p'$, $l$ is
the third (exchanged) particle, $a=m_j/(m_j+m_l)$, $b=m_i/(m_i+m_l)$ and
$\mu_{il}^{-1}=m_i^{-1}+m_l^{-1}$. The denominator is $z-\Delta_\alpha$ minus the free three-body
kinetic energy $p^2/2m_i+p'^2/2m_j+(\bm p+\bm p')^2/2m_l$. Here $Z$ includes the angular
integration, i.e.\ it is $4\pi$ times the $s$-wave component of the momentum-space kernel.

In a coupled two-body block, all channels need a common pair energy. We define it in the first
(reference) channel of the block and shift it by the threshold differences for the other channels.
Isospin-averaged masses are used, and Coulomb is not included in the three-body equations. The
elastic amplitude between deuteron states is
\begin{equation}
\begin{split}
T_0(q,k)&=\langle\phi_d\,q|U_{11}|\phi_d\,k\rangle,\\
\langle\phi_d\,q|&=\sum_m u_m\langle g_m\,q|G_0(-B_d),
\end{split}
\label{eq:T0}
\end{equation}
where $u$ is the normalized deuteron vertex and $G_0(-B_d)$ is the free $NN$ propagator at the
deuteron energy. On shell, $q=k$, this coincides with folding $X_{(d,m)(d,n)}$ with $u$, because
the $NN$ propagator in $X$ is then evaluated at $-B_d$. Off shell the two differ (Sec.~\ref{sec:wf}).
Then $f_0(k)=-\pi\nu\,T_0(k,k)$ with $\nu=m_K2m_N/(m_K+2m_N)$. This is the two-body relation
$f=-4\pi^2\nu T$ of Sec.~\ref{sec:twobody} applied to the $s$-wave part of $T$, which is $T_0/4\pi$ in the
normalization of Eq.~\eqref{eq:AGS} ($\langle\bm k|\bm k'\rangle=\delta^3(\bm k-\bm k')$, deuteron vertex normalized to $\langle\phi_d|\phi_d\rangle=1$).

\subsection{Contour rotation above the breakup threshold}\label{sec:rot}
For $z=-B_d+k^2/2\nu+\ii0$ the kernel has three kinds of singularity. First, the deuteron pole of
$\tau_{NN}$ at $p''=k+\ii0$. Second, logarithmic singularities from the three-body propagator in
the open $\pi\Sigma N$ channel, and, above $k_{\rm br}=\sqrt{2\nu B_d}=41.8$~MeV/$c$, also in the
$\Kb NN$ channel. Third, two-body branch points.

Rotating the integration contour, $p\to q\,\ee^{-\ii\theta}$, removes all three. The denominator
becomes $z-\Delta_\alpha-\ee^{-2\ii\theta}\mathcal T$ with $\mathcal T\ge0$, so it no longer
vanishes, and the two-body energies acquire a positive imaginary part.

The inhomogeneous term $Z(q\ee^{-\ii\theta},k)$ and the on-shell back-substitution contain one real
and one rotated momentum, so they need a separate check. For the deuteron channel the denominator
can be written as
\begin{equation}
D=-B_d-\frac1{m_N}\Bigl[\Bigl(p+\frac{kx}2\Bigr)^2+\frac{k^2(1-x^2)}4\Bigr].
\end{equation}
For $p=q\ee^{-\ii\theta}$ this vanishes for some $|x|\le1$ only if
\begin{equation}
k\ \ge\ k_c(\theta)=\frac{2\sqrt{m_NB_d}}{\tan\theta}.
\end{equation}
For $\theta=10^\circ$, $k_c=519$~MeV/$c$. The analogous condition for the form factors,
$k\ge\beta\cot\theta$, is far less restrictive. Contour rotation therefore introduces no
singularity over the whole femtoscopic range.

The complex-energy method, in contrast, fails near threshold. There $f_0$ depends on $\sqrt{z+B_d}$
and is not analytic in the regulator $\varepsilon$, so the extrapolation $\varepsilon\to0$ is not
reliable.

For pole searches we continue to complex $z$ as follows. A pair energy with $\mathrm{Im}\,E_2<0$
that lies above its own threshold is evaluated on the second sheet ($\kappa\to-\kappa$). This
corresponds to continuation from the physical region. The resulting poles lie on the physical
$\Kb NN$ sheet and the unphysical $\pi\Sigma N$ sheet.

\subsection{$K^-d$ wave function and correlation function}\label{sec:wf}
The exact projection of the three-body scattering state onto the deuteron is
\begin{equation}
\psi_k(r)=j_0(kr)+2\nu\int_0^\infty\!\dd q\,q^2\,j_0(qr)\,\frac{T_0(q,k)}{k^2-q^2+\ii0},
\label{eq:psi}
\end{equation}
with $T_0$ of Eq.~\eqref{eq:T0}. This follows from $|\Psi\rangle=|\phi_d\,\bm k\rangle+G_1(z)V^1|\Psi\rangle$,
with $G_1=(z-H_0-V_{NN})^{-1}$ and $V^1$ the interactions in the other pairs. Since
$\phi_d$ is an eigenstate of $H_0+V_{NN}$, $\langle\phi_d\,\bm q|G_1(z)=(z+B_d-q^2/2\nu)^{-1}\langle\phi_d\,\bm q|$,
and $\langle\phi_d\,\bm q|V^1|\Psi\rangle=\langle\phi_d\,\bm q|U_{11}|\phi_d\,\bm k\rangle$. The projection
therefore contains all Faddeev components of $\Psi$. If instead the $NN$ propagator in the bra is
evaluated at the three-body energy, i.e.\ $X_{(d,m)(d,n)}(q,k)$ is folded with $u$, one obtains the
projection of the $NN$ Faddeev component alone; this follows from
$\langle\phi_d|G_0(z')|g_m\rangle\tau_{mn}(z')=u_n/(z'+B_d)$ for any rank of the $NN$ potential.
The difference is the overlap of the $\Kb N$ (and $\pi Y$) Faddeev components with the deuteron.
It is not small: it changes the strong correlation function by up to 0.045 at $R_{\rm A}=4.39$~fm
and by 0.01 at $R_{\rm A}=8.3$~fm. All results below use the full projection.

We obtain the half-off-shell amplitude on the real $q$ axis from the rotated solution by Nystr\"om
interpolation. The principal value in Eq.~\eqref{eq:psi} is handled by subtraction. With
$F(q)=2\nu q^2j_0(qr)T_0(q,k)$ and the cutoff $Q$ of the $q$ grid,
\begin{equation}
\begin{split}
\int_0^Q\!\dd q\,\frac{F(q)}{k^2-q^2+\ii0}={}&\int_0^Q\!\dd q\,\frac{F(q)-F(k)}{k^2-q^2}\\
&+\frac{F(k)}{2k}\ln\frac{Q+k}{Q-k}-\frac{\ii\pi F(k)}{2k},
\end{split}
\end{equation}
and the contribution above $Q$ is negligible. For $r>20$~fm
we use the asymptotic form $j_0(kr)+f_0\ee^{\ii kr}/r$. Equation~\eqref{eq:psi} reaches this form
to $10^{-3}$ of the scattered wave already at $r=10$~fm, below and above the breakup threshold.

The correlation function follows from the Koonin--Pratt formula~\cite{Koonin1977,Pratt1990},
\begin{equation}
\begin{split}
C(k)&=\int\dd^3r\,S(r)\,|\Psi_k(\bm r)|^2,\\
S(r)&=(4\pi R^2)^{-3/2}\ee^{-r^2/4R^2}.
\end{split}
\end{equation} Here $S$ is the distribution of the separation between the kaon and the deuteron
centre of mass at emission. The internal structure of the deuteron enters through $\Psi_k$; how
the deuteron is formed in the collision is not modelled. ALICE defines its radius as the standard
deviation of a three-dimensional Gaussian distribution of the pair separation in the pair rest
frame~\cite{ALICE_Kd}, i.e.\ the width per Cartesian component, so $R_{\rm A}=\sqrt2R$ (the rms
separation is $\sqrt3R_{\rm A}$). Fits of $R$ to the data (Sec.~\ref{sec:corr}) confirm this
conversion.
The strong interaction modifies only the $s$ wave; all other partial waves are pure Coulomb.

\subsubsection{Coulomb (approximate)}
 The point Coulomb interaction is added at the $K^-d$ two-body
level as follows. We construct a complex, energy-dependent local potential
$V(r;k)=\lambda(k)\,\ee^{-r^2/b^2}$ that reproduces the AGS amplitude $f_0(k)$ exactly at each $k$.
We then solve the Schr\"odinger equation with this potential plus the Coulomb potential exactly.
The full Coulomb wave is computed from $M(-\ii\eta,1,\ii\xi)$, using its series and asymptotic
expansions, and checked against a partial-wave sum.

We do not use the phase-equivalent potential for the strong part as well. Without Coulomb, its
correlation function differs from the exact AGS result by up to 0.006 at $R=3.1$~fm
($R_{\rm A}=4.39$~fm), and other local forms differ by up to 0.02 (Sec.~\ref{sec:forms}). We
therefore use
\begin{equation}
C(k)=C^{\rm strong}_{\rm AGS}(k)+\bigl[C^{\rm strong+C}_{\rm eff}(k)-C^{\rm strong}_{\rm eff}(k)\bigr],
\label{eq:hybrid}
\end{equation}
taking only the Coulomb correction from the effective potential. Equation~\eqref{eq:hybrid} assumes
that the Coulomb correction depends on the on-shell amplitude but not on the short-distance
structure of the three-body wave function. We test this assumption in Sec.~\ref{sec:forms} with
twelve phase-equivalent potentials of different off-shell form, including nonlocal separable ones.
The Coulomb correction changes by at most 0.03, or 4\% of its size, between them. This test covers
two-body potentials only. An exact two-body treatment of Coulomb with the nonlocal AGS
amplitude~\cite{Albaladejo2025}, and ultimately Coulomb in the three-body equations, are left for
future work.

\subsection{Kaonic deuterium (approximate)}
The 1s level is obtained from the same phase-equivalent potential, with point Coulomb and the
physical $K^-d$ reduced mass. Here $\lambda(k)$ is fitted for $k\le30$~MeV/$c$ as a polynomial in
$k^2$ and continued to the atomic energy ($E\approx-10.4$~keV, i.e.\
$k^2\approx-2\times10^{-4}$~fm$^{-2}$), so the continuation itself is very short. The complex
energy is found by matching the outward regular solution to the decaying Whittaker solution, with
$\varepsilon_{1s}=E_C-\mathrm{Re}\,E$ and $\Gamma_{1s}=-2\,\mathrm{Im}\,E$.

The procedure follows Refs.~\cite{Shevchenko2012,RevaiShevchenko2014}, which also use a two-body
$K^-d$ potential that reproduces the three-body amplitude near threshold. The main ambiguity is the
off-shell form of this potential, not the continuation. We estimate it from the spread over the
twelve forms of Sec.~\ref{sec:forms}. The accuracy of such a reduction has been tested against
exact three-body calculations with Coulomb~\cite{Doleschall2015,Revai2016}: for realistic
coupled-channel $\Kb N$ potentials an optical $K^-d$ potential reproduces the exact shift to a few
percent but overestimates the width by 5--10\%~\cite{Revai2016}. We use these calculations to
calibrate our own reduction (Sec.~\ref{sec:kdres}).

\subsection{Levels of approximation}\label{sec:levels}
The calculation has three levels with different accuracy:
\begin{enumerate}
\item The strong-interaction $K^-d$ amplitude, on and off shell, is the exact solution of the AGS
equations within the model space: $s$-wave separable two-body interactions, the listed channels,
isospin-averaged masses, no Coulomb.
\item The correlation function uses the exact deuteron-projected wave function, Eq.~\eqref{eq:psi}, for the strong part.
The Coulomb correction is approximate, Eq.~\eqref{eq:hybrid}.
\item The kaonic-deuterium level is obtained from a two-body effective potential constructed from
the three-body amplitude; this step is approximate.
\end{enumerate}

\section{Validation and numerical accuracy}\label{sec:val}

\subsection{Benchmarks}
 With the 2011 one- and two-pole potentials, our AGS calculation gives
$a_{K^-d}=-1.495+0.981\ii$ and $-1.569+1.111\ii$~fm, against the published full coupled-channel
values $-1.49+0.98\ii$ and $-1.57+1.11\ii$~fm~\cite{Shevchenko2011}. The kaonic-deuterium levels of
Ref.~\cite{Shevchenko2012} are reproduced to 3~eV: we obtain $-769.9/814.4$ and
$-810.5/905.7$~eV, against $-767/810$ and $-809/902$~eV for $\varepsilon_{1s}/\Gamma_{1s}$. The
corrected Deser formula~\cite{Deser1954,Meissner2004} underestimates $\Gamma_{1s}$ by about 30\%.

\subsection{Numerical convergence}
 Appendix~\ref{app:numerics} collects the tests. Increasing the
momentum grid from $N_p=32$ to 64 changes $a_{K^-d}$ by less than 0.02\%, and results do not
depend on $\theta$ in the range $5^\circ$--$20^\circ$ (poles: $25^\circ$--$35^\circ$). The on-shell amplitude $f_0(k)$ at
$\theta=10^\circ$ and $15^\circ$ agrees to $\sim10^{-3}$ up to 250~MeV/$c$. Changes of $N_p$,
$\theta$, the real-axis $q$ grid and the matching radius change the strong correlation function by
at most $10^{-4}$ for $R_{\rm A}\ge4.39$~fm (Appendix~\ref{app:numerics}), more than 100 times less
than the spread of Sec.~\ref{sec:forms}.

\subsubsection{Independent implementation}
 An independent implementation of the AGS equations,
written separately in a different language, with its own extraction of the two-body parameters and
a different momentum grid, reproduces $a_{K^-d}$ for all four potentials to 0.01~fm, $f_0(k)$ for
5--235~MeV/$c$ to 0.008~fm, and the strong correlation function to $1.1\times10^{-3}$ for
$R_{\rm A}\ge4.39$~fm.

\subsection{Quasi-bound pole}
 The position of the $S=1$ $\Kb NN$ quasi-bound pole is very
sensitive to the $\Sigma N$--$\Lambda N$ interaction (Table~\ref{tab:pole}). We list several
$\Sigma N$ and $\pi N$ inputs in order to identify those that correspond to Ref.~\cite{Shevchenko2025}.
With the $\pi N$ input of Ref.~\cite{Shevchenko2025} and no $\Sigma N$ interaction, its B-model poles
are reproduced to 0.3~MeV in $B$ and 1~MeV in $\Gamma$, and its A-model poles to 0.9~MeV in $B$.
This suggests that the earlier discrepancy comes mainly from the $\Sigma N$ treatment. We cannot
fully confirm this, because the $\Sigma N$ input of Ref.~\cite{Shevchenko2025} is not completely
specified there. All poles are given as $E=-B-\ii\Gamma/2$ relative to the $\Kb NN$ threshold, on
the physical $\Kb NN$ and unphysical $\pi\Sigma N$ sheets.

\begin{table*}[t]
\caption{$S=1$ $\Kb NN$ quasi-bound state, $B/\Gamma$ in MeV, for different $\Sigma N$ and $\pi N$
inputs, compared with Ref.~\cite{Shevchenko2025}. The pole is at $E=-B-\ii\Gamma/2$ relative to
the $\Kb NN$ threshold.}
\label{tab:pole}
\begin{ruledtabular}
\begin{tabular}{lcccc}
model, $\Sigma N$ & no $\pi N$ & $\pi N$ (OIKS) & $\pi N$ (Ref.~\cite{Shevchenko2025}) & Ref.~\cite{Shevchenko2025}\\
\hline
1-pole B, $S=1$ & 3.27/41.3 & 4.14/39.2 & 4.98/34.1 & 6.1/38.0\\
1-pole B, spin-indep. & 1.13/38.8 & 1.99/37.2 & 3.19/32.9 & \\
1-pole B, none  & 4.72/49.3 & 5.79/46.6 & 6.43/39.0 & \\
2-pole B, none  & 5.21/45.5 & 6.03/42.5 & 6.25/34.7 & 6.0/34.0\\
1-pole A, none  & 5.37/44.3 & 6.27/42.8 & 6.85/36.6 & 6.0/38.0\\
2-pole A, none  & 6.06/42.8 & 6.77/40.9 & 6.91/33.8 & 6.0/32.4\\
\end{tabular}
\end{ruledtabular}
\end{table*}

\subsection{Dependence on the form of the effective potential}\label{sec:forms}
The Coulomb correction of Eq.~\eqref{eq:hybrid} and the atomic level both rely on a two-body
potential that is fixed only on shell. The same construction also tests how far the on-shell
amplitude determines the correlation function. We construct twelve potentials that
reproduce $f_0(k)$ exactly at every $k$ but differ off shell:
\begin{itemize}
\item local potentials $\lambda(k)v(r)$ with Gaussian ($b=0.8$, 1.6, 2.5~fm), Woods--Saxon
($R_0=2.0$~fm, $a=0.5$~fm) and repulsive-core [$v=\ee^{-r^2/b_1^2}-2\ee^{-r^2/b_2^2}$,
$b_1=2.0$~fm, $b_2=0.6$~fm] profiles;
\item nonlocal separable potentials $\lambda(k)|g\rangle\langle g|$ with the Yamaguchi form factor
$g(r)=\ee^{-\beta r}/r$, $\beta=1.0$, 1.5 and 2.5~fm$^{-1}$.
\end{itemize}
For a local profile the equation $f_{\rm eff}(k;\lambda)=f_0(k)$ has several solutions. They differ
in the number $n$ of zero-energy bound states supported by $\mathrm{Re}\,V$. We locate all solutions
at $k=5$~MeV/$c$ and follow the $n=0$ and $n=1$ branches continuously in $k$. Solutions with
$n\ge2$ imply additional deep states and are not used. The Gaussian with $b=0.8$~fm has no $n=0$
branch. For the separable potentials $\lambda(k)$ is unique and is obtained in closed form. With
Coulomb, their wave function is $u=F_0+\tau\langle g|F_0\rangle\,G_Cg$, with the Coulomb Green's
function built from $F_0$ and $H_0^+$. The atomic level follows from $1=\lambda(E)\langle
g|G_C(E)|g\rangle$, and an independent direct integration agrees with it to 0.1~eV.

Table~\ref{tab:forms} shows the results for 2-pole A; the other models behave in the same way.
\begin{itemize}
\item The Coulomb correction changes by at most 0.03 (at $k^*=5$~MeV/$c$, where the correction
itself is $\approx0.8$). For the other models the largest change is 0.027--0.030. The change in
$\chi^2$ is at most 0.4.
\item The strong-interaction correlation functions of the twelve forms differ from each other by
up to 0.027--0.032 at $R_{\rm A}=4.39$~fm, 0.009--0.012 at 6.48~fm and 0.005--0.006 at 8.30~fm
(range over the four models). The spread is largest at low $k^*$ and decreases above the breakup
threshold (Fig.~\ref{fig:offshell}a). The on-shell amplitude therefore fixes $C(k)$ only to this
accuracy, and the uncertainty grows rapidly as the source becomes smaller.
\item The exact AGS result lies inside the band of the twelve forms at every $k^*$, for all
three radii and all models. The separable potential with
$\beta=1.0$~fm$^{-1}$ reproduces it to $\le2\times10^{-3}$ at all three radii and for all models. Local
potentials deviate by up to 0.017--0.021 at $R_{\rm A}=4.39$~fm, more on the $n=1$ branches than
on the $n=0$ branches. In this sense the deuteron-projected three-body wave function behaves at
short distances like that of a nonlocal potential of range $\approx1$~fm.
\item The kaonic-deuterium level varies by 39--43~eV in $\varepsilon_{1s}$ and 75--84~eV in
$\Gamma_{1s}$ over the twelve forms. This is somewhat larger than the spread within
the Gaussian family alone. The separable forms give the smallest widths, but the width stays above the measured
value for every form.
\end{itemize}

\begin{table*}[t]
\caption{Twelve effective potentials phase-equivalent to the AGS amplitude (2-pole A), with $n$
the number of bound states of $\mathrm{Re}\,V$. Columns: largest change of the Coulomb correction
relative to the baseline (three radii); largest deviation of the strong-only correlation from the
exact AGS result at $R_{\rm A}=4.39$~fm, below and above the breakup threshold; $\chi^2$ for 72
points (bin-averaged theory) with the corresponding Coulomb correction; kaonic-deuterium shift and
width before calibration (eV, $\pi N$ OIKS).}
\label{tab:forms}
\begin{ruledtabular}
\begin{tabular}{lcccccrr}
form & $n$ & $\max|\Delta C_{\rm Coul}|$ & \multicolumn{2}{c}{$\max|C^{\rm s}_{\rm eff}-C^{\rm s}_{\rm AGS}|$} & $\chi^2$ & $\varepsilon_{1s}$ & $\Gamma_{1s}$\\
 & & & $k<k_{\rm bu}$ & $k>k_{\rm bu}$ & & & \\
\hline
Gaussian, $b=0.8$ & 1 & 0.013 & 0.010 & 0.005 & 62.3 & $-890$ & 915\\
Gaussian, $b=1.6$ (baseline) & 0 & 0 & 0.006 & 0.004 & 62.1 & $-889$ & 962\\
Gaussian, $b=1.6$ & 1 & 0.004 & 0.012 & 0.007 & 62.0 & $-882$ & 976\\
Gaussian, $b=2.5$ & 0 & 0.012 & 0.008 & 0.004 & 61.9 & $-880$ & 983\\
Gaussian, $b=2.5$ & 1 & 0.029 & 0.016 & 0.010 & 61.9 & $-855$ & 988\\
Woods--Saxon & 0 & 0.001 & 0.009 & 0.005 & 62.0 & $-887$ & 974\\
Woods--Saxon & 1 & 0.010 & 0.016 & 0.009 & 61.9 & $-874$ & 982\\
repulsive core & 0 & 0.002 & 0.009 & 0.005 & 62.0 & $-886$ & 977\\
repulsive core & 1 & 0.011 & 0.018 & 0.010 & 62.0 & $-872$ & 977\\
separable, $\beta=1.0$ & 0 & 0.007 & 0.002 & 0.001 & 62.1 & $-891$ & 967\\
separable, $\beta=1.5$ & 1 & 0.003 & 0.002 & 0.002 & 62.2 & $-894$ & 944\\
separable, $\beta=2.5$ & 1 & 0.010 & 0.009 & 0.005 & 62.3 & $-891$ & 911\\
\end{tabular}
\end{ruledtabular}
\end{table*}

\section{Results}

\subsection{$K^-d$ amplitude}
\begin{figure}[t]
\includegraphics[width=\columnwidth]{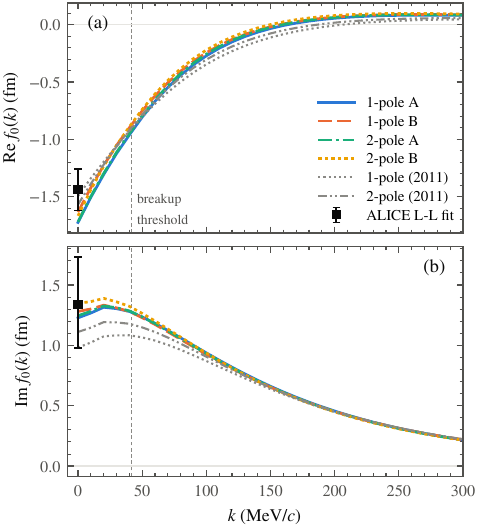}
\caption{(a) Real and (b) imaginary parts of the $s$-wave $K^-d$ elastic amplitude
$f_0(k)$ as a function of the $K^-d$ c.m.\ momentum, from the full coupled-channel AGS equations
($\Kb NN$--$\pi\Sigma N$--$\pi\Lambda N$; no $\pi N$; $\Sigma N$ with $S=1$) for the four potentials of
Ref.~\cite{Shevchenko2025}. Gray: 2011 one- and two-pole potentials~\cite{Shevchenko2011}. The square is the L-L
scattering length of ALICE~\cite{ALICE_Kd}, shown at $k=0$ for orientation; the dashed line marks the breakup threshold.}
\label{fig:f0}
\end{figure}

Figure~\ref{fig:f0} shows $f_0(k)$ for the four potentials. The scattering lengths are
$a_{K^-d}=-1.72+1.23\ii$ (1-pole A), $-1.63+1.28\ii$ (1-pole B), $-1.72+1.25\ii$ (2-pole A) and
$-1.66+1.35\ii$~fm (2-pole B). Including $\pi N$ (OIKS) makes $\mathrm{Re}\,a$ more negative by
0.02--0.045~fm, and changing the $\Sigma N$ input moves it by up to $\pm0.1$~fm.

The L-L fit of ALICE gives $-1.44\pm0.18+\ii(1.34\pm0.36)$~fm~\cite{ALICE_Kd}. This comparison is
only indicative and is not used as a test of the calculation, because the L-L analysis neglects the energy dependence and the short-range
structure that we find to matter.

The amplitude passes smoothly through the breakup threshold, and $\mathrm{Im}\,f_0$ has its maximum
close to it. Fig.~\ref{fig:f0} shows central values only; the input dependence is quantified for
the scattering length above and for the observables below.

\subsection{Correlation functions}\label{sec:corr}
\begin{figure*}[t]
\includegraphics[width=\textwidth]{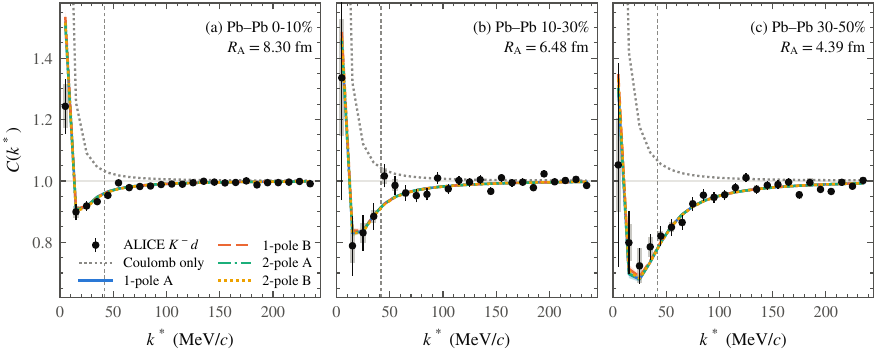}
\caption{$K^-d$ correlation functions in Pb--Pb collisions at $\sqrt{s_{NN}}=5.02$~TeV for the
0--10\%, 10--30\% and 30--50\% centrality classes [(a)--(c); ALICE source radii
$R_{\rm A}=8.30$, 6.48 and 4.39~fm]~\cite{ALICE_Kd} (points: statistical errors, boxes: systematic) compared with
the AGS calculation with approximate Coulomb correction, Eq.~\eqref{eq:hybrid}, without free parameters. The theory is
evaluated at bin centres, without $\pi N$, and uses the ALICE source radii with a Gaussian source.
Bands: envelope of the Coulomb correction over the twelve effective-potential forms of
Sec.~\ref{sec:forms}. Dotted: Coulomb only; dashed vertical line: breakup threshold.}
\label{fig:corr}
\end{figure*}

Figure~\ref{fig:corr} compares the calculated correlation functions with the ALICE
data~\cite{ALICE_Kd}. We use the source radii determined by ALICE and fit no further parameter.
These radii were obtained by ALICE from L-L fits to the same correlation functions, so they are
not independent of the data; we therefore also fit $R$ below. The femtoscopic results are given
without $\pi N$, which changes $\chi^2$ by less than 0.2; the atomic results include it
(Sec.~\ref{sec:kdres}). The form of the effective potential enters only through the Coulomb
correction; the band shows its variation over the twelve forms of Sec.~\ref{sec:forms}.

The strong interaction turns the large Coulomb enhancement into a depletion for
$15\lesssim k^*\lesssim80$~MeV/$c$. This depletion is reproduced in all centrality classes.

\subsubsection{Definition of $\chi^2$}
 We use
$\chi^2=\sum_i[(C_i^{\rm exp}-C_i^{\rm th})/\sigma_i]^2$ with
$\sigma_i^2=\sigma_{i,\rm stat}^2+\sigma_{i,\rm syst}^2$, summed over the 24 bins of each of the
three centrality classes ($N=72$). Point-to-point correlations of the systematic uncertainties and
the uncertainties of the ALICE source radii are not included, because no covariance matrix is
available. The values below should therefore be read as a measure of agreement, not as rigorous
goodness-of-fit statistics. As the opposite limit we also treat the systematic uncertainty as
fully correlated within each centrality class, with one Gaussian nuisance parameter per class.

The theory is averaged over each 10~MeV/$c$ bin with the phase-space weight $k^2$. The detector
response is not public. We model momentum resolution by a three-dimensional Gaussian smearing of
width $\sigma$ in $k^*$; this is a sensitivity test, not a replacement for the full response.

With bin averaging we obtain $\chi^2=62.1$, 61.8, 62.1 and 62.0 (1-pole A, 1-pole B, 2-pole A,
2-pole B), compared with 969 for Coulomb only; at bin centres the values are 68.2--68.9. With
fully correlated systematic uncertainties $\chi^2=87.6$--88.7 for $N=72$ (statistical errors only:
96.0--96.4); the fitted nuisance parameters are $-0.7$, $+0.3$ and $+0.2$ for the three classes. Smearing
with $\sigma=3$ (6)~MeV/$c$ changes $\chi^2$ by less than 0.5 (4.0). Omitting the first bin gives
61.7--62.0 for $N=69$. Including $\pi N$ changes $\chi^2$ by less than 0.2.

Fitting $R$ in each centrality class instead (bin centres) gives $R_{\rm A}=8.00$--8.12,
6.96--7.04 and 4.58--4.61~fm, with $\chi^2=65$--66 for 69 degrees of freedom. These agree with
the ALICE values 8.30, 6.48 and 4.39~fm within $1.2\sigma$.

The model differences ($\Delta\chi^2\le0.3$) are not significant. At these source sizes,
femtoscopy does not discriminate between one- and two-pole $\Kb N$ dynamics.

\subsubsection{Source shape}
\label{sec:source} 
\begin{figure*}[t]
\includegraphics[width=\textwidth]{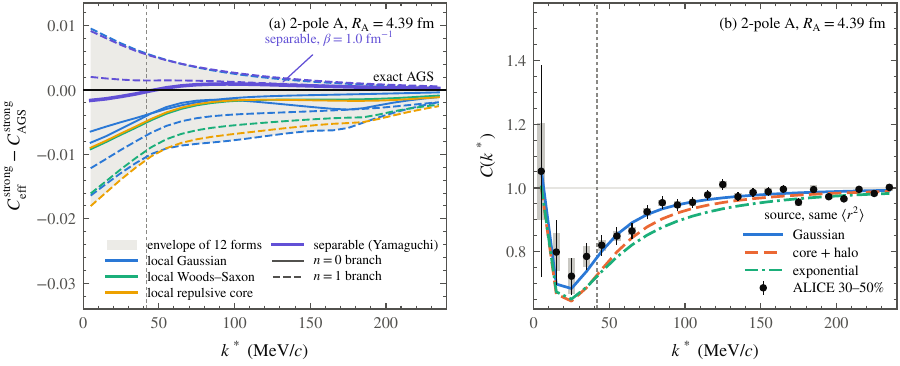}
\caption{(a) Strong-only correlation function from the twelve phase-equivalent potentials minus
the exact AGS result (full deuteron projection, Eq.~\eqref{eq:psi}), 2-pole A, $R_{\rm A}=4.39$~fm. Solid: $n=0$ branches; dashed: $n=1$; thick line: separable
potential with $\beta=1.0$~fm$^{-1}$; shaded: envelope of the twelve forms. The vertical dashed
line marks the breakup threshold. (b) Correlation function for the 30--50\% class with Gaussian,
exponential and core-plus-halo sources of the same $\langle r^2\rangle$ (Sec.~\ref{sec:source}),
compared with the ALICE data.}
\label{fig:offshell}
\end{figure*}

The calculation above uses a Gaussian source. To test
this assumption we replace it by two non-Gaussian sources with the same $\langle
r^2\rangle=6R^2$: an exponential, $S\propto\ee^{-r/a}$ with $a=R/\sqrt2$, and a core-plus-halo
source, $0.75$ Gaussian (radius $\sqrt{2/3}\,R$) plus $0.25$ exponential ($a=R$). The deuteron is
still treated as a point particle, and the Coulomb correction is computed with the same source.
At fixed $\langle r^2\rangle$ the correlation function changes by up to 0.072 (exponential) and
0.057 (core plus halo) (Fig.~\ref{fig:offshell}b). The model differences, by comparison, are
0.007--0.017 for $k^*\ge15$~MeV/$c$ (up to 0.05 in the first bin). With the ALICE radii, $\chi^2$
is 290--298 for the exponential and 116--122 for the core-plus-halo source (Gaussian: 62). If the
scale of each source is refitted in every centrality class, the minima are $\chi^2=59$ (Gaussian),
59 (core plus halo) and 65 (exponential), with scale factors relative to the ALICE radii of
0.98--1.08, 1.13--1.28 and 1.35--1.40, respectively. The data are thus described equally well by
different sources once the scale is free, and the preferred scale depends on the assumed shape. The
information on short-range $K^-d$ dynamics in these data therefore cannot be separated from the
assumed source shape. A source model constrained independently, for example by the $K^+d$
correlation in the same events, would be needed.

\subsection{Kaonic deuterium}\label{sec:kdres}
Table~\ref{tab:kd} gives the baseline results ($\Sigma N$ with $S=1$, $\pi N$ OIKS, TSN $NN$,
Gaussian $b=1.6$~fm, $n=0$) before and after calibration, together with the uncertainty components
for both $\varepsilon_{1s}$ and $\Gamma_{1s}$. The components are estimated as follows:
\begin{itemize}
\item Shape: half the full spread over the twelve effective-potential forms of
Sec.~\ref{sec:forms}.
\item $\Sigma N$: the largest deviation when the spin-independent version is used or the
interaction is omitted.
\item $\pi N$: the largest deviation when $\pi N$ is omitted or the input of
Ref.~\cite{Shevchenko2025} is used. The latter has $a_{3/2}$ three times the experimental value,
so this component is probably conservative.
\item Masses (isospin breaking): our three-body equations are in the isospin basis and cannot
contain the $K^-p$/$\Kb^0n$ threshold splitting itself. As a calculated proxy we repeat the full
AGS calculation with all hadron masses set to the charged values ($K^-$, $p$, $\pi^\pm$,
$\Sigma^\pm$) and to the neutral values ($\Kb^0$, $n$, $\pi^0$, $\Sigma^0$). This moves the $\Kb
NN$ threshold by $\mp3.3$~MeV and the $\Kb N$ threshold by $\mp2.6$~MeV. The level changes by at most 6~eV in $\varepsilon_{1s}$ and 14~eV
in $\Gamma_{1s}$ (Table~\ref{tab:iso}). A particle-basis calculation~\cite{Shevchenko2012} found
a $\sim2\%$ change in $\mathrm{Re}\,a_{K^-d}$, i.e.\ $\approx15$~eV with the slope
$\partial\varepsilon_{1s}/\partial\,\mathrm{Re}\,a\approx390$~eV/fm of our calculations. We
therefore use $\pm15$~eV for both quantities. This value covers our calculated variation and the
published particle-basis result, but it is still not a full particle-basis calculation.
\item $NN$: the difference to a one-term Yamaguchi $NN$ potential ($\beta=1.4488$~fm$^{-1}$, same
$B_d$). This is the largest component for $\Gamma_{1s}$, 68--101~eV.
\item Extrapolation: the baseline fits $\lambda(k^2)$ by a quadratic polynomial in $k^2$ on
$0\le k\le30$~MeV/$c$ (16 points). Using degree 1 or 3 and the ranges $k\le14$ and 20~MeV/$c$
changes $\varepsilon_{1s}$ and $\Gamma_{1s}$ by at most 0.7~eV for all models, for both the
baseline local and the $\beta=1.0$~fm$^{-1}$ separable form. We use 1~eV.
\item Calibration: half the range of the exact/optical ratios (see below).
\end{itemize}
The components are combined in quadrature. Not included are the deuteron $D$ state, the
non-mesonic absorption $K^-NN\to YN$, the Coulomb interaction in the three-body equations, and
off-shell forms of the effective potential outside the twelve tested ones
(Sec.~\ref{sec:limitations}).

\subsubsection{Calibration with exact three-body results}
 Refs.~\cite{Doleschall2015,Revai2016}
computed the 1s level exactly, from the three-body equations with Coulomb, for seven $\Kb N$
interactions: four one-channel potentials and three realistic coupled-channel ones. For each case we
recover $a_{K^-d}$ from the published corrected-Deser value and apply our own reduction, with the
same twelve effective-potential forms. Our two-body results agree with the optical-potential values
published in these references to about 2\%. The ratios exact/ours are 0.972--1.002 for
$|\varepsilon_{1s}|$ and 0.899--0.985 for $\Gamma_{1s}$; the coupled-channel cases give the smaller
width ratios. We apply the central values, $0.989\pm0.015$ and $0.944\pm0.043$ (half range), to our
results. This assumes that the accuracy of the reduction is similar for the present interactions;
the calibration is therefore an estimate.

\begin{figure}[t]
\includegraphics[width=\columnwidth]{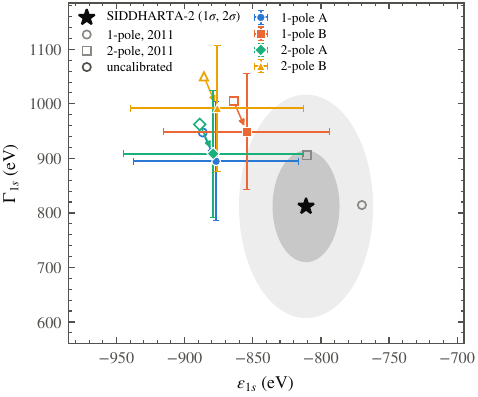}
\caption{Kaonic deuterium 1s shift and width, compared with SIDDHARTA-2~\cite{SIDDHARTA2_KD}
($1\sigma$, $2\sigma$). Filled symbols: calibrated values with the total theoretical uncertainties of
Table~\ref{tab:kd}; small open symbols and arrows: the same before calibration. Gray open
symbols: 2011 potentials fitted to KEK kaonic-hydrogen data (spin-independent $\Sigma N$, no
$\pi N$, uncalibrated).}
\label{fig:kd}
\end{figure}

After calibration, $\varepsilon_{1s}=-854$ to $-879$~eV and $\Gamma_{1s}=895$--992~eV
(Table~\ref{tab:kd}, Fig.~\ref{fig:kd}). The shift agrees with SIDDHARTA-2 within
$0.7$--$1.0\sigma$, and the width is larger than measured by $0.6$--$1.2\sigma$. Without the
calibration the pulls are $-0.8$ to $-1.2\sigma$ and $+0.9$ to $+1.6\sigma$. The calibration
corrects only the two-body reduction. Non-mesonic absorption, which is absent both here and in the
calibration cases, would increase the width, so the calibrated width is a lower estimate in this
respect. For comparison,
exact three-body calculations with other $\Kb N$ interactions give
$\Gamma_{1s}=928$--1004~eV~\cite{Revai2016} and $\simeq1016$~eV~\cite{Hoshino2017}.

\subsubsection{Sign of the $\Sigma N$--$\Lambda N$ transition}
 The relative sign of the off-diagonal
strength $\lambda_{\Sigma N,\Lambda N}$ with respect to the meson--baryon couplings does not affect
two-body $\Sigma N$ or $\Lambda N$ observables, and it is not fixed by data. With explicit $\pi\Lambda$
channels it does enter the three-body problem. Our baseline uses the sign as printed in Table~IV of
Ref.~\cite{Shevchenko2011} with the coupling order of Sec.~\ref{sec:ags}. Reversing it changes
$\mathrm{Re}\,a_{K^-d}$ by $+0.14$--0.19~fm and $\varepsilon_{1s}$ by $+67$ to $+74$~eV, i.e.\ by more than
any component of Table~\ref{tab:kd}; the calibrated shifts then agree with experiment within
$0.5\sigma$. Because this is a convention of the input that should be fixed by the authors of
the interaction, we show it separately and do not include it in the totals.

\begin{table}[tb]
\caption{Mass dependence of the AGS result: isospin-averaged (baseline), charged and neutral mass
sets, with $\pi N$ (OIKS). $a_{K^-d}$ in fm, $\varepsilon_{1s}$ and $\Gamma_{1s}$ in eV (baseline
effective potential).}
\label{tab:iso}
\begin{ruledtabular}
\begin{tabular}{llccc}
model & masses & $a_{K^-d}$ & $\varepsilon_{1s}$ & $\Gamma_{1s}$\\
\hline
1-pole A & averaged & $-1.745+1.206\ii$ & $-886.7$ & 947.6\\
 & charged & $-1.752+1.200\ii$ & $-888.8$ & 942.0\\
 & neutral & $-1.746+1.221\ii$ & $-888.7$ & 958.6\\
1-pole B & averaged & $-1.671+1.263\ii$ & $-864.0$ & 1005.0\\
 & charged & $-1.669+1.261\ii$ & $-863.3$ & 1004.0\\
 & neutral & $-1.683+1.271\ii$ & $-869.3$ & 1008.4\\
2-pole A & averaged & $-1.746+1.226\ii$ & $-888.9$ & 962.4\\
 & charged & $-1.753+1.217\ii$ & $-891.0$ & 954.3\\
 & neutral & $-1.750+1.245\ii$ & $-892.3$ & 976.0\\
2-pole B & averaged & $-1.709+1.334\ii$ & $-885.8$ & 1050.6\\
 & charged & $-1.710+1.328\ii$ & $-885.5$ & 1045.9\\
 & neutral & $-1.721+1.347\ii$ & $-891.5$ & 1058.5\\
\end{tabular}
\end{ruledtabular}
\end{table}

\begin{table*}[t]
\caption{Kaonic deuterium (eV). Uncalibrated baseline values, uncertainty components, and calibrated
values with total uncertainty. The calibrated value is the uncalibrated one times the ratio of
Sec.~\ref{sec:kdres}; the total is the quadrature sum of the scaled components and the calibration
component. Pulls are $(\text{th}-\text{exp})/\sqrt{\delta_{\rm th}^2+\delta_{\rm exp}^2}$ with
SIDDHARTA-2~\cite{SIDDHARTA2_KD}, $\varepsilon_{1s}=-810.9\pm24.6$ and $\Gamma_{1s}=812\pm103$~eV.}
\label{tab:kd}
\begin{ruledtabular}
\begin{tabular}{llrrrrrrrrrr}
model & & uncal. & shape & $\Sigma N$ & $\pi N$ & $NN$ & mass & extr & calib. & calibrated & pull\\
\hline
1-pole A & $\varepsilon_{1s}$ & $-887$ & 19 & 39 & 32 & 20 & 15 & 1 & 13 & $-877\pm61$ & $-1.0$\\
         & $\Gamma_{1s}$ & 948 & 38 & 36 & 26 & 89 & 15 & 1 & 41 & $895\pm109$ & $+0.6$\\
1-pole B & $\varepsilon_{1s}$ & $-864$ & 21 & 40 & 35 & 11 & 15 & 1 & 13 & $-854\pm61$ & $-0.7$\\
         & $\Gamma_{1s}$ & 1005 & 38 & 59 & 29 & 68 & 15 & 1 & 43 & $949\pm106$ & $+0.9$\\
2-pole A & $\varepsilon_{1s}$ & $-889$ & 20 & 39 & 42 & 22 & 15 & 1 & 13 & $-879\pm66$ & $-1.0$\\
         & $\Gamma_{1s}$ & 962 & 39 & 27 & 24 & 101 & 15 & 1 & 41 & $909\pm116$ & $+0.6$\\
2-pole B & $\varepsilon_{1s}$ & $-886$ & 21 & 36 & 43 & 11 & 15 & 1 & 13 & $-876\pm63$ & $-1.0$\\
         & $\Gamma_{1s}$ & 1051 & 42 & 69 & 28 & 73 & 15 & 1 & 45 & $992\pm116$ & $+1.2$\\
\end{tabular}
\end{ruledtabular}
\end{table*}

\subsection{Joint analysis with kaonic hydrogen}
The exact kaonic-hydrogen values of the 2025 potentials, $\varepsilon_{1s}=-292$ to $-314$~eV and
$\Gamma_{1s}=601$ to 640~eV~\cite{Shevchenko2025}, already agree with the new SIDDHARTA-2 result,
$-303.0\pm17.2$~eV and $607\pm62$~eV~\cite{SIDDHARTA2_KH}.

We performed an exploratory refit to both atoms. The two-body observables are computed in the
particle basis with physical masses, using the corrected Deser formula for kaonic hydrogen. The
difference between this evaluation and the exact values of Ref.~\cite{Shevchenko2025}, taken at the
original parameters, is subtracted as a fixed offset. The $\chi^2$ contains seven observables:
kaonic hydrogen $\varepsilon_{1s}$ and $\Gamma_{1s}$; the ratios $\gamma$, $R_c$, $R_n$ with their
experimental errors; and kaonic deuterium $\varepsilon_{1s}$ and $\Gamma_{1s}$ (uncalibrated), with the
experimental error and a theoretical error of 20~eV and 70~eV added in quadrature. Two further
terms constrain the upper $\Lambda(1405)$ pole to stay within $\pm3$~MeV of its original position.

The free parameters are $\lambda^{I=1}_{\Kb N\Kb N}$, $\lambda^{I=1}_{\Kb N\pi\Sigma}$,
$\lambda^{I=1}_{\Kb N\pi\Lambda}$ and $\lambda^{I=0}_{\Kb N\Kb N}$, with the ranges held fixed. That
gives 9 terms and 4 parameters, i.e.\ 5 degrees of freedom. Each $\chi^2$ evaluation involves a
full AGS calculation, done with a reduced grid that agrees with the full one to 2.5~eV in
$\varepsilon_{1s}$ and 9~eV in $\Gamma_{1s}$.

Table~\ref{tab:fit} lists the fitted parameters. The errors are from the Gauss--Newton covariance,
with the Jacobian recomputed at the minimum by central differences. The correlation matrices are
given in Appendix~\ref{app:corr}. The three $I=1$ strengths are strongly correlated:
$\rho\simeq0.8$--$0.97$ for the A models and $\rho\ge0.99$ for the B models. In the B models the
data therefore constrain essentially one combination of them. The smallest singular value of the
normalized Jacobian is 1.0--2.5, against 180--650 for the largest. The flat direction is dominated
by $\lambda^{I=1}_{\Kb N\Kb N}$. The problem is therefore ill-conditioned: the Gauss--Newton
covariance is only a local approximation, and we cannot exclude other local minima. We present the
fit as exploratory; it does not determine the individual $I=1$ strengths.

\begin{figure*}[t]
\includegraphics[width=\textwidth]{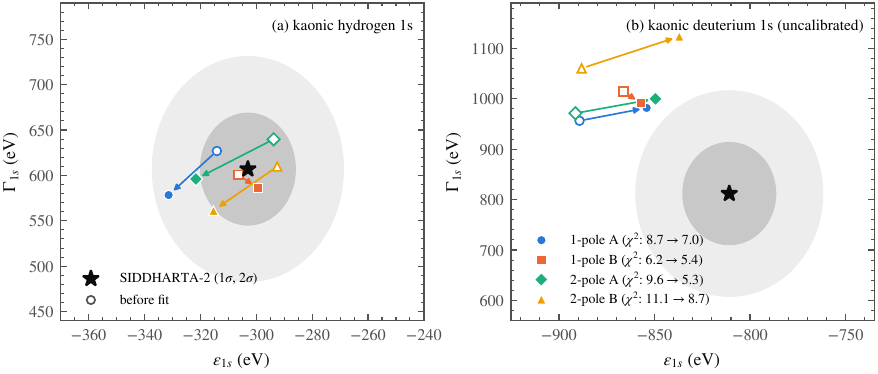}
\caption{Exploratory joint fit to SIDDHARTA-2 kaonic hydrogen (a)~\cite{SIDDHARTA2_KH} and kaonic deuterium
[(b); full AGS with $\pi N$, uncalibrated]~\cite{SIDDHARTA2_KD} in the shift--width plane. Open symbols: original
2025 potentials of Ref.~\cite{Shevchenko2025}; filled symbols: refitted potentials (arrows), with
$\chi^2$ before and after the fit given in the legend. Gray ellipses: experimental $1\sigma$ and $2\sigma$ regions.}
\label{fig:joint}
\end{figure*}

The $\chi^2$ decreases from 6--11 to 5.3--8.7 (Fig.~\ref{fig:joint}). Moving
$\varepsilon^d_{1s}$ toward experiment requires a less attractive $I=1$ interaction, and that
shifts kaonic hydrogen away from the measurement. Within this parametrization the two atoms favor
different directions. The width $\Gamma^d_{1s}$ does not decrease (980--1120~eV before
calibration, 925--1057~eV after). Freeing in addition the $\Kb N$ and $\pi\Lambda$ ranges
(2-pole A) lowers $\chi^2$ only from 5.32 to 4.80, with $\Gamma^d_{1s}\simeq1010$~eV. Since the fit
uses the uncalibrated atomic values, it is exploratory.

The refitted parameters describe the ALICE correlation equally well ($|\Delta\chi^2|\le0.5$).

\begin{table*}[t]
\caption{Joint fit: free parameters before (first line) and after (second line) the fit, with
covariance errors, and $\chi^2$ for 5 degrees of freedom. The resulting $K^-p$ scattering length
(no Coulomb) and upper $\Lambda(1405)$ pole are also given.}
\label{tab:fit}
\begin{ruledtabular}
\begin{tabular}{lccccccc}
model & $\lambda^{1}_{\Kb N\Kb N}$ & $\lambda^{1}_{\Kb N\pi\Sigma}$ & $\lambda^{1}_{\Kb N\pi\Lambda}$ & $\lambda^{0}_{\Kb N\Kb N}$ & $\chi^2$ & $a_{K^-p}$ (fm) & pole (MeV)\\
\hline
1-pole A & $-0.21$ & 1.11 & 0.69 & $-1.96$ & 8.65 & & \\
         & $0.43\pm0.36$ & $1.32\pm0.11$ & $0.89\pm0.14$ & $-1.974\pm0.017$ & 7.03 & $-0.82+0.90\ii$ & $1430.2-32.7\ii$\\
1-pole B & 0.66 & 2.00 & 0.41 & $-1.85$ & 6.24 & & \\
         & $0.46\pm0.51$ & $1.90\pm0.24$ & $0.38\pm0.06$ & $-1.867\pm0.019$ & 5.41 & $-0.72+0.84\ii$ & $1427.4-38.3\ii$\\
2-pole A & $-0.11$ & 1.19 & 1.30 & $-1.95$ & 9.56 & & \\
         & $0.90\pm0.37$ & $1.50\pm0.10$ & $1.86\pm0.23$ & $-1.961\pm0.014$ & 5.32 & $-0.77+0.89\ii$ & $1430.1-42.5\ii$\\
2-pole B & 0.90 & 2.00 & 0.47 & $-1.64$ & 11.14 & & \\
         & $2.30\pm0.90$ & $2.55\pm0.32$ & $0.61\pm0.09$ & $-1.646\pm0.015$ & 8.67 & $-0.78+0.85\ii$ & $1428.7-44.5\ii$\\
\end{tabular}
\end{ruledtabular}
\end{table*}

\section{Limitations}\label{sec:limitations}

The following approximations are not covered by the uncertainty budget of Table~\ref{tab:kd}.
Each should be addressed before the conclusions can be regarded as final.

\begin{enumerate}
\item \emph{Coulomb.} Coulomb is not included in the three-body equations. In the correlation
function it is included through the approximation of Eq.~\eqref{eq:hybrid}. For kaonic deuterium
it acts only at the level of the two-body effective potential.

\item \emph{Two-body reduction for the atom.} The phase-equivalent potential is varied over twelve
local and separable forms on two branches, and the spread is included in the budget. Forms outside
these families are not excluded. The calibration on exact three-body
results~\cite{Doleschall2015,Revai2016} is transferred from other $\Kb N$ interactions. A
three-body calculation with Coulomb and the present interactions would remove this step.

\item \emph{Partial waves.} All interactions act only in the $s$ wave. The deuteron has no $D$
state, and $p$-wave $K^-d$ scattering is neglected. The $D$ state can couple to higher $K^-d$ orbital
waves. Realistic deuterons have a $D$-state probability of 5--7\%; earlier Faddeev calculations of
$a_{K^-d}$ used such deuterons~\cite{Bahaoui2003}, but we do not have a calculation within one
model that isolates the $D$-state effect. Both effects are expected to be small near threshold but
have not been quantified. They may become relevant toward $k^*\sim200$~MeV/$c$.

\item \emph{Absorption channels.} Non-mesonic absorption $K^-NN\to YN$ is not included. It would
increase $\Gamma_{1s}$ and so would not reduce the excess of the calculated width, with or without
the calibration.

\item \emph{Masses.} The three-body equations use one mass per isospin multiplet. The
charged/neutral variation of Table~\ref{tab:iso} is a calculated proxy; the threshold splitting
itself requires a particle-basis calculation.

\item \emph{Femtoscopy.} The baseline source is Gaussian and universal~\cite{Epelbaum2026}.
Non-Gaussian sources with the same $\langle r^2\rangle$ change $C(k)$ more than the $\Kb N$ model
does (Sec.~\ref{sec:source}). The source refers to the deuteron centre of mass. The deuteron
structure is contained in the three-body wave function, but its formation in the collision is not
modelled. For the smallest source ($R_{\rm A}=4.4$~fm, compared with a deuteron rms radius of about
2~fm) the resulting change of the effective source may be comparable to the source-shape effect of
Sec.~\ref{sec:source}; we have not quantified it. The ALICE detector response and the
correlations of the systematic uncertainties are not included.

\item \emph{Input precision and conventions.} The published two-body strengths are rounded. This
matters most for the $\Sigma N$ interaction, to which the results are most sensitive. The relative
sign of the $\Sigma N$--$\Lambda N$ transition strength (Sec.~\ref{sec:kdres}) is not fixed by
two-body data and moves $\varepsilon_{1s}$ by about 70~eV.
\end{enumerate}

\section{Discussion and conclusions}

We have presented a coupled-channel Faddeev (AGS) description of $K^-d$ femtoscopy that is
numerically exact in the strong interaction within the restricted model space of Sec.~\ref{sec:formalism}. Together with kaonic deuterium, we have compared
it with the new ALICE and SIDDHARTA-2 data. Our findings are:
\begin{enumerate}
\item Contour rotation solves the AGS equations for real on-shell momenta above the breakup
threshold, up to $k_c(\theta)=2\sqrt{m_NB_d}/\tan\theta$. The deuteron-projected $K^-d$ wave
function follows exactly from the half-off-shell amplitude. This technique can be used for other
femtoscopic three-body systems.

\item With the ALICE source radii, which ALICE obtained from the same data, and no further parameter,
the strong AGS amplitudes with an approximate Coulomb correction are consistent with the ALICE
$K^-d$ correlation functions in all centrality classes ($\chi^2=62$--89 for 72 points, depending on
the treatment of the systematic uncertainties). Fitted radii agree with those of ALICE within
$1.2\sigma$. The ALICE radii refer to the per-component width of the pair separation and must be
converted accordingly.

\item The deuteron projection of the three-body wave function must include all Faddeev
components; the $NN$ component alone changes the correlation function by up to 0.045 at the
smallest ALICE source. With the full projection, twelve phase-equivalent potentials give
strong-interaction correlation functions that differ by up to 0.03 at $R_{\rm A}=4.39$~fm, and
the exact result lies inside their band. A nonlocal separable potential of range $\approx1$~fm
reproduces it to $2\times10^{-3}$. The on-shell amplitude thus fixes $C(k)$ only at this level for
the smallest ALICE source, and less well for smaller sources. Scattering lengths extracted with
asymptotic-wave-function models, such as L-L, carry a corresponding model dependence.

\item The same correlation functions depend more strongly on the shape of the source, by up to
0.07 at fixed $\langle r^2\rangle$. Short-range $K^-d$ dynamics can be extracted from femtoscopy
only with an independently constrained source.

\item Within the quoted uncertainty budget, the shift of kaonic deuterium is $0.8$--$1.2\sigma$ from
SIDDHARTA-2 and the width $0.9$--$1.6\sigma$ above it. Calibrating the two-body reduction on seven
exact three-body calculations reduces these to $0.7$--$1.0\sigma$ and $0.6$--$1.2\sigma$. The
budget does not include three-body Coulomb, the deuteron $D$ state or non-mesonic absorption; the
last would increase the width. A three-body calculation with Coulomb and the present interactions
is needed before the width can be used as a constraint.

\item The $NN$ and $\Sigma N$--$\Lambda N$ inputs are the largest sources of theoretical
uncertainty, comparable to the experimental error; the sign of the $\Sigma N$--$\Lambda N$
transition strength alone moves the shift by about 70~eV. The same interaction controls the
binding of the $S=1$ $\Kb NN$ quasi-bound state.
\end{enumerate}

At present, neither the femtoscopic data nor the exploratory, ill-conditioned joint analysis of both
atoms distinguishes between the four $\Kb N$ potentials considered here. For femtoscopy, the source shape is the leading limitation. Kaonic deuterium becomes a sharper constraint on the $I=1$
antikaon--nucleon interaction once the hyperon--nucleon input and the treatment of Coulomb in the
three-body system are improved.

\section*{Data availability}
The code, input files and numerical results that support the findings of this article are
available from the author on request. The ALICE data are available from HEPData~\cite{ALICE_Kd}.

\begin{acknowledgments}
AI-assisted tools were used in the drafting of the manuscript and debugging of computational codes.
\end{acknowledgments}

\appendix
\section{Spin--isospin recoupling coefficients}\label{app:recoupling}
The coefficients are overlaps $R_{ij}^\alpha=\langle(jl)I_i,\,i;\tfrac12|(il)I_j,\,j;\tfrac12\rangle$.
The isospin part is computed from Clebsch--Gordan coefficients in the product basis, with the pair
coupled first and the coupling orders given in Sec.~\ref{sec:ags}. The spin part is $+1$ in all cases for
$S=1$, since the meson is spinless and the two baryons are always coupled to total spin 1.

The nonzero isospin coefficients are listed below. A superscript on a pair gives its isospin, and
the notation $X\leftrightarrow Y$ means an overlap between a pair $X$ in one partition and a pair
$Y$ in another. All $\Sigma N$ and $\Lambda N$ coefficients have the same values in the mirror
channels.
\begin{itemize}
\item $\Kb NN$: $NN^{0}\leftrightarrow\Kb N^{0}=\pm\tfrac12$ and
$NN^{0}\leftrightarrow\Kb N^{1}=\mp\tfrac{\sqrt3}2$. The upper sign is for partition 2, the
lower for partition 3; the sign change reflects the antisymmetry of the $I=0$ $NN$ pair.
\item $\Kb NN$, between partitions 2 and 3:
$\Kb N^{I}\leftrightarrow\Kb N^{I'}=\begin{pmatrix}1/2&\sqrt3/2\\ \sqrt3/2&-1/2\end{pmatrix}$ for
$I,I'=0,1$.
\item $\pi\Sigma N$: $\pi\Sigma^{0}\leftrightarrow\Sigma N^{1/2}=1/\sqrt3$,
$\pi\Sigma^{0}\leftrightarrow\Sigma N^{3/2}=\sqrt{2/3}$,
$\pi\Sigma^{1}\leftrightarrow\Sigma N^{1/2}=-\sqrt{2/3}$, and
$\pi\Sigma^{1}\leftrightarrow\Sigma N^{3/2}=1/\sqrt3$.
\item $\pi\Lambda N$: $\pi\Lambda^{1}\leftrightarrow\Lambda N^{1/2}=-1$.
\end{itemize}
\begin{itemize}
\item $\pi N$ in $\pi\Sigma N$: $\pi\Sigma^{0}\leftrightarrow\pi N^{1/2}=1/\sqrt3$,
$\pi\Sigma^{0}\leftrightarrow\pi N^{3/2}=\sqrt{2/3}$, $\pi\Sigma^{1}\leftrightarrow\pi N^{1/2}=\sqrt{2/3}$,
$\pi\Sigma^{1}\leftrightarrow\pi N^{3/2}=-1/\sqrt3$; $\Sigma N^{1/2}\leftrightarrow\pi N^{1/2}=-1/3$,
$\Sigma N^{1/2}\leftrightarrow\pi N^{3/2}=2\sqrt2/3$, $\Sigma N^{3/2}\leftrightarrow\pi N^{1/2}=2\sqrt2/3$,
$\Sigma N^{3/2}\leftrightarrow\pi N^{3/2}=1/3$.
\item $\pi N$ in $\pi\Lambda N$: $\pi\Lambda^{1}\leftrightarrow\pi N^{1/2}=1$ and
$\Lambda N^{1/2}\leftrightarrow\pi N^{1/2}=-1$; $\pi N^{3/2}$ does not couple for total $I=1/2$.
\end{itemize}
The same values hold in the mirror channels. The magnitudes of the $\Kb NN$ coefficients are the
standard $6j$ values.

\section{Numerical parameters and convergence}\label{app:numerics}
The momentum grid uses Gauss--Legendre points mapped as $p=c\tan[\pi(1+x)/4]$ with
$c=1~\mathrm{fm}^{-1}$ and $N_p=48$--80 points. Angular integrals use $N_x=24$--40 points. The
contour rotation angle is $\theta=10^\circ$ for scattering and $25^\circ$ for pole searches.

The convergence tests are:
\begin{itemize}
\item $a_{K^-d}$: changing $N_p$ from 32 to 64 changes the result by less than 0.02\%; changing
$\theta$ from $5^\circ$ to $20^\circ$ changes it by less than $10^{-4}$.
\item $f_0(k)$: results at $\theta=10^\circ$ and $15^\circ$ differ by at most $10^{-3}$ for
$k\le250$~MeV/$c$.
\item Real-axis half-off-shell amplitude: independent of $\theta$ to $10^{-6}$ (relative to its
maximum) for $q<1$~fm$^{-1}$. For $q>1$~fm$^{-1}$, where $|T_0|$ is small, the Nystr\"om
interpolation depends on $\theta$ and $N_p$ by up to 4--15\% of the maximum. This region does not
affect $C(k)$ at the level quoted below.
\item Correlation function (2-pole A, 45--125~MeV/$c$, $R_{\rm A}\ge4.39$~fm): changing $N_p$ from
80 to 96 changes $C(k)$ by at most $3\times10^{-6}$; $\theta$ from $10^\circ$ to $15^\circ$ by
$9\times10^{-5}$; the real-axis $q$ grid from 400 points on $[0,6]$~fm$^{-1}$ to 800 points on
$[0,10]$~fm$^{-1}$ by $10^{-7}$; the matching radius from 10 to 40~fm by less than $10^{-5}$.
The wave function of Eq.~\eqref{eq:psi} agrees with its asymptotic form to $1.2\times10^{-3}$ of the
scattered wave for $r\ge10$~fm, for $k^*$ between 25 and 155~MeV/$c$. 
\item Pole positions: changing $\theta$ from $25^\circ$ to $35^\circ$ changes them by less than
0.001~MeV.
\end{itemize}

The principal-value integral in Eq.~\eqref{eq:psi} uses 400 Gauss points on $[0,6]$~fm$^{-1}$,
with an analytic tail correction. For $r\le20$~fm the radial integrals use 200 Gauss points, and the
asymptotic form is used beyond.

The Coulomb function $M(-\ii\eta,1,\ii\xi)$ is evaluated by its series for $\xi<20$ and by the
asymptotic expansion, truncated at its smallest term, for $\xi\ge20$. The two agree to $10^{-8}$ at
the switch point. At low momenta ($k\le15$~MeV/$c$), where an independent partial-wave sum converges, the Coulomb
correlation function agrees with it to better than $10^{-3}$.

For the atomic level, the pure Coulomb case reproduces $E_C=-10.4056$~keV to better than
$10^{-4}$~eV.

The outgoing Coulomb function $H_0^+$ is started from its asymptotic expansion (DLMF 33.11.1) at
$\rho\ge60$ and integrated inward; the Wronskian $F_0H_0^{+\prime}-F_0'H_0^+=-k$ holds to
$10^{-12}$. For the effective potentials of Sec.~\ref{sec:forms}, the reproduced $f_0(k)$ agrees
with the AGS value to $10^{-11}$~fm, and the separable wave functions satisfy their
integro-differential equation to the accuracy of the finite-difference check
($\le1.5\times10^{-5}$ relative).

\section{Correlation matrices of the joint fit}\label{app:corr}
Correlation coefficients $\rho_{ij}=\mathrm{cov}_{ij}/(\sigma_i\sigma_j)$ of the fitted parameters
$x_1=\lambda^{1}_{\Kb N\Kb N}$, $x_2=\lambda^{1}_{\Kb N\pi\Sigma}$, $x_3=\lambda^{1}_{\Kb N\pi\Lambda}$
and $x_4=\lambda^{0}_{\Kb N\Kb N}$. The covariance is $(J^{\rm T}J)^{-1}$, with $J$ the Jacobian of the
normalized residuals at the minimum (central differences, step $2\times10^{-3}\max(|x_i|,0.1)$).
The resulting errors agree with those from the fit itself to 2\% (8\% for 2-pole B).

\begin{table}[h]
\caption{Correlation coefficients of the joint-fit parameters.}\label{tab:corr}
\begin{ruledtabular}
\begin{tabular}{lcccccc}
model & $\rho_{12}$ & $\rho_{13}$ & $\rho_{23}$ & $\rho_{14}$ & $\rho_{24}$ & $\rho_{34}$\\
\hline
1-pole A & $+0.975$ & $+0.881$ & $+0.809$ & $-0.401$ & $-0.539$ & $+0.018$\\
1-pole B & $+0.996$ & $+0.991$ & $+0.995$ & $+0.226$ & $+0.250$ & $+0.337$\\
2-pole A & $+0.974$ & $+0.874$ & $+0.792$ & $-0.601$ & $-0.727$ & $-0.240$\\
2-pole B & $+0.999$ & $+0.997$ & $+0.998$ & $+0.363$ & $+0.365$ & $+0.421$\\
\end{tabular}
\end{ruledtabular}
\end{table}
In the fit with free ranges (2-pole A), the largest correlations are
$\rho(\lambda^{0}_{\Kb N\Kb N},\beta_{\Kb N})=-0.986$,
$\rho(\lambda^{1}_{\Kb N\pi\Lambda},\beta_{\pi\Lambda})=+0.908$ and
$\rho(\lambda^{1}_{\Kb N\pi\Sigma},\beta_{\pi\Lambda})=-0.878$.

\bibliography{kd_ags}

\end{document}